\documentclass[reprint, superscriptaddress, amsmath, amssymb, aps, prx, floatfix]{revtex4-2}

\usepackage[normalem]{ulem}
\usepackage{braket}
\usepackage{printlen} 
\usepackage{amsthm}
\usepackage{isotope}
\usepackage[
    per-mode=symbol,
    retain-zero-uncertainty=true
    ]{siunitx}
\DeclareSIUnit{\gauss}{G}
\DeclareSIUnit{\phonons}{phonons}
\usepackage{braket}
\usepackage{color}
\usepackage{graphicx}
\graphicspath{{supp_mat_figures/}}
\usepackage{dcolumn}
\usepackage{bm}
\usepackage{hyperref}

\hypersetup{
pdftitle={A scanning Purcell camera monitoring neutral atoms in an optical-tweezer array},
pdfauthor={M. Seubert, E. Distante, G. Rempe, S. Welte},
pdfkeywords = {Optical Tweezers, cold atoms, cavity QED},
colorlinks=true, linkcolor=[RGB]{0,0,0}, citecolor=magenta, filecolor=[RGB]{0,0,0}, urlcolor=[RGB]{45,48,146}}

\usepackage[
    per-mode=symbol,
    retain-zero-uncertainty=true
    ]{siunitx}

\usepackage{bm}
\usepackage{enumerate}
\usepackage{tikz}
\usepackage{dsfont}
\usetikzlibrary{quantikz}
\usepackage{lipsum} 
\usepackage{subcaption}
\usepackage{ragged2e}
\DeclareCaptionJustification{justified}{\justifying}
\usepackage{printlen}
\usepackage{etoolbox}
\makeatletter
\def\maketitle{
\@author@finish
\title@column\titleblock@produce
\suppressfloats[t]}
\makeatother
\newcounter{PRLsections}

\newcounter{PRLsubsections}[section]

\usepackage{xpatch}
\xpretocmd{\section}{\setcounter{PRLsubsections}{0}}{}{}

\usepackage{wasysym}
\usepackage[OT2,T1]{fontenc}
\DeclareSymbolFont{cyrletters}{OT2}{wncyr}{m}{n}
\DeclareMathSymbol{\Sha}{\mathalpha}{cyrletters}{"58}

\usepackage[innercaption]{sidecap}
\sidecaptionvpos{figure}{c}
\DeclareSymbolFont{yhlargesymbols}{OMX}{yhex}{m}{n} 
\DeclareMathAccent{\widehat}{\mathord}{yhlargesymbols}{"62}
\usepackage{multirow}
\usepackage{array}
\newcolumntype{L}[1]{>{\raggedright\let\newline\\\arraybackslash\hspace{0pt}}m{#1}}
\newcolumntype{C}[1]{>{\centering\let\newline\\\arraybackslash\hspace{0pt}}m{#1}}
\newcolumntype{R}[1]{>{\raggedleft\let\newline\\\arraybackslash\hspace{0pt}}m{#1}}

\usepackage{pgfplots}
\usepackage{pgf}

\newcommand{\be}{\begin{equation}} 
\newcommand{\ee}{\end{equation}}

\newtoggle{arXiv} 

\toggletrue{arXiv} 

\usepackage{pgfplots}
\pgfplotsset{compat=1.18}

\begin{document}

\preprint{APS/123-QED}

\title{A scanning Purcell camera monitoring neutral atoms in an optical-tweezer array}

\author{Matthias Seubert}
\affiliation{Max-Planck-Institute of Quantum Optics, Hans-Kopfermann-Strasse 1, 85748 Garching, Germany}

\author{Emanuele Distante}
\affiliation{Dipartimento di Fisica e Astronomia, Università degli Studi di Firenze, Via G. Sansone 1, 50019 Sesto Fiorentino, Italy}

\author{Gerhard Rempe}
\affiliation{Max-Planck-Institute of Quantum Optics, Hans-Kopfermann-Strasse 1, 85748 Garching, Germany}

\author{Stephan Welte}
\email[E-mail: ]{stephan.welte@pi5.uni-stuttgart.de}
\affiliation{5. Physikalisches Institut and Center for Integrated Quantum Science and Technology, Universität Stuttgart, Pfaffenwaldring 57, 70569 Stuttgart, Germany}
 
\begin{abstract}
\medskip 

\noindent 
\noindent The operation of a quantum machine requires measurements faster than its quantum resources are depleted, whether through loss of coherence or loss of the qubits. In neutral-atom systems, measurements are conventionally performed by imaging a set of atoms, and the efficiency of photon collection determines the duration. In free space, only a few photons are collected by the imaging optics, requiring each atom to scatter many photons to produce a detectable signal, which makes imaging inherently slow. As each scattered photon imparts recoil, this also induces atom loss.  Here, we overcome these limitations by employing a combination of an optical cavity and a movable, tightly focused resonant laser beam as a fast readout tool for an array of tweezer-trapped \isotope[87]{Rb} atoms. Instead of taking a picture of the entire atom array in parallel, the beam sequentially illuminates each trap. Efficient Purcell-enhanced fluorescence collection enables high-fidelity ($F\geq99.9\%$) atom detection within at most \SI{15}{\micro\second} per trap. Using this information, subsequent atom rearrangements enable the generation of defect-free atom arrays without using a standard camera. The new imaging technique is fast and exhibits a low single-shot atom-loss probability in the $10^{-4}$ range.

\end{abstract}

\maketitle 

\noindent Quantum machines combine quantum hardware with a classical controller, and measurement provides the only feedback channel between the two. The operation rate of such a machine is therefore bounded from below by the inverse duration of its measurement time. In tweezer arrays of neutral atoms, a leading platform for quantum computing \cite{bluvstein2024, chiu2025, manetsch2025, radnaev2025}, quantum networks \cite{reiserer2015, menon2024, hartung2024, deSantis2026}, and quantum metrology \cite{kaufman2021}, measurement must not only read out the state of the qubits but also build and maintain the register itself. Atoms are loaded stochastically from a reservoir \cite{schlosser2001}, arranged into defect-free arrays \cite{kim2016, barredo2016, endres2016}, lost due to background-gas collisions, and reloaded during operation \cite{gyger2024, chiu2025}. Each of these steps requires determining the atomic configuration, and measurement is conventionally realized by taking an image of the array, which limits the speed of the entire experimental cycle. In current experiments, this task relies on fluorescence imaging with a camera behind high-numerical-aperture (NA) optics which only collects a small fraction of the scattered photons. Many photons must therefore be scattered by each atom, with each scattering event imparting a recoil. As a result, the detection process is slow and causes heating. Its duration limits the duty cycle of array preparation and, when measurement is part of the protocol itself, as in quantum error correction \cite{bluvstein2024} or continuous reloading \cite{chiu2025}, the speed of the machine. Microsecond imaging timescales have been reached for selected species with a large mass, and an extremely fast imaging transition \cite{muzi2025} and in alkalis using real-time adaptive single-site resolved light-shifting \cite{zeng2026}.

\begin{figure*}[t]
\includegraphics[width=0.8\textwidth]{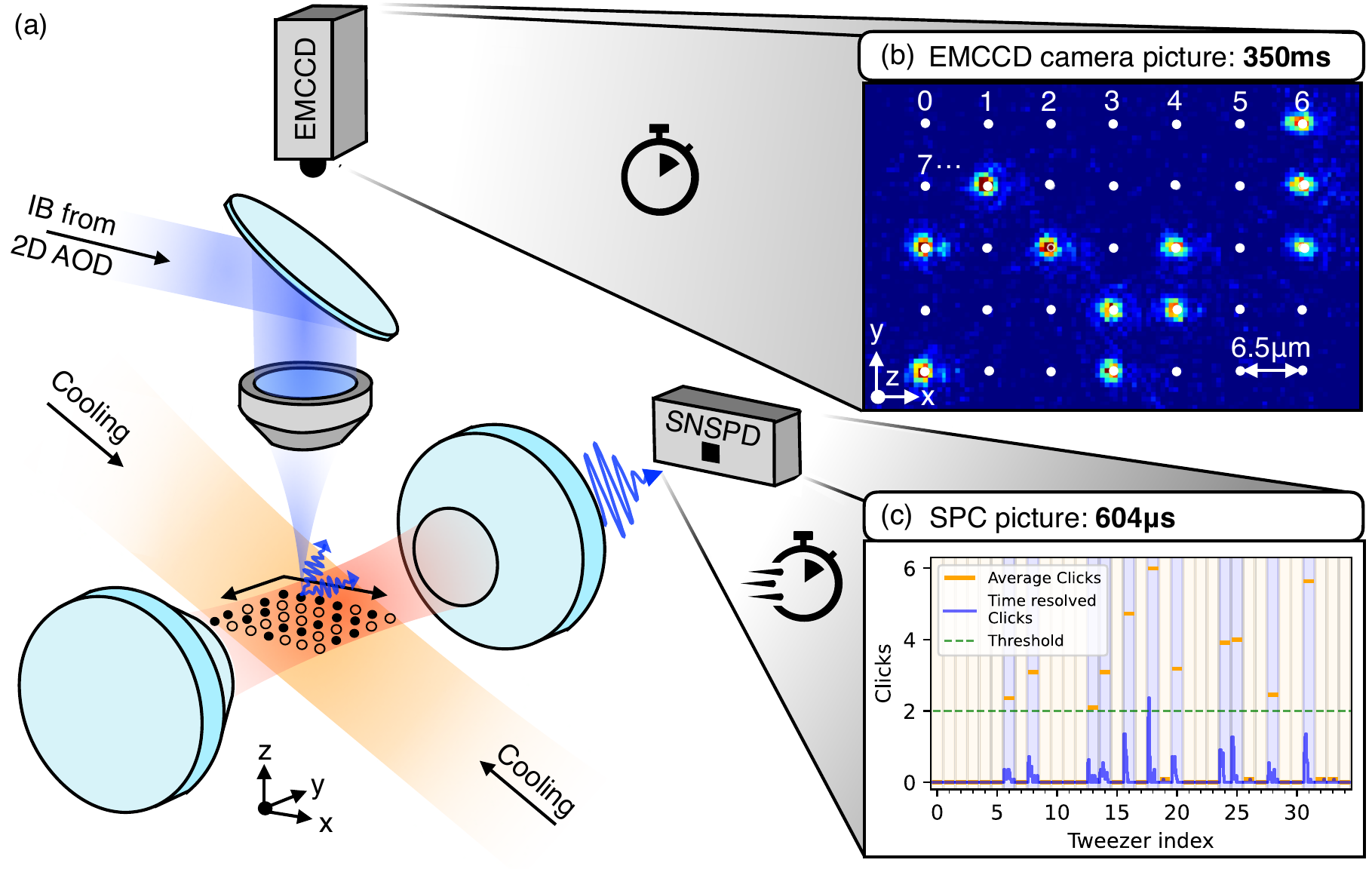}
\caption{(a) Setup consisting of an optical cavity (mirrors shown as light blue cones), a high NA objective (gray cone above the cavity), an EMCCD camera, and an SNSPD detector. A resonant imaging beam (IB, blue) is steered over the stochastically loaded 2D tweezer array. Light scattered by the atoms is collected in the cavity mode and directed to an SNSPD. The array can also be illuminated with a global cooling beam (orange) impinging transversally. Pictures of the atom array are taken with either an EMCCD or the SPC. (b) Picture of the atom array taken with the EMCCD camera. The camera exposure time for this picture is \SI{350}{\milli\second}. (c) `SPC picture'. The array is probed one by one with the local IB. If the number of clicks on the SNSPD exceeds/falls below a threshold of 1.5 photons in \SI{15}{\micro\second}, we identify the tweezer trap as occupied/empty. Here, the exposure time is $7\times5\times\SI{17.25}{\micro\second}=\SI{604}{\micro\second}$, a speedup of almost 3 orders of magnitude compared to the previously employed EMCCD camera.}
\label{fig:Fig1}
\end{figure*}

Here, we demonstrate an entirely different approach for imaging an atom-tweezer array. Extending cavity-based techniques for monitoring single atoms \cite{mabuchi1996, munstermann1999, hood2000, kubanek2009, deist2022a, grinkemeyer2025}, we monitor multiple intra-cavity atoms confined in tweezer traps. This approach is simple to implement, species-agnostic, resource-efficient, does not require any conventional camera hardware, gives short measurement times, and is ideally suited for small and medium-sized arrays of atoms. We use an optical cavity as a readout tool and scan a tightly focused, resonant laser beam sequentially over the individual tweezers. The cavity efficiently collects fluorescence photons, which are then outcoupled and measured by a highly efficient superconducting nanowire single-photon detector (SNSPD). Purcell-enhanced fluorescence collection enables us to measure each trap’s occupancy within a few microseconds, with \SI{99.9}{\percent} single-atom detection fidelity. This `scanning Purcell camera' (SPC) is almost three orders of magnitude faster than the conventional camera-based imaging previously employed in our setup \cite{seubert2025} for an array size of tens of atoms, a typical size in state-of-the-art tweezer-cavity setups \cite{hartung2024, wang2025_2, ho2025, deSantis2026}. Compared to standard imaging with a camera, the enhanced collection efficiency of the cavity reduces the scattered photons per atom, leading to a low single-shot atom-loss probability of around $10^{-4}$. We use information exclusively from the SPC to sort the partially filled array into a defect-free structure. Our SPC is a valuable tool for quantum network architectures and connected quantum computers \cite{kimble2008, wehner2018, covey2023}, which can be implemented with minimal overhead and has the potential to boost the duty cycle of connected quantum network nodes.

We use the experimental setup described in detail in \cite{hartung2024, seubert2025}. A schematic of our experiment is shown in Fig. \ref{fig:Fig1} (a). The setup contains optics for generating a two-dimensional optical tweezer array filled with \isotope[87]{Rb} atoms within the fundamental mode of a high-finesse optical cavity. The distance between the cavity mirrors is \SI{486}{\micro\meter}. Our cavity has a finesse of $\mathcal{F}=6\times10^{4}$ and, averaging over all allowed $\ket{\text{F}=2}{\rightarrow}\ket{\text{F'}=3}$ transitions, we achieve a single-atom cooperativity of up to $C=g^2/(2\kappa\gamma)=1.4$. Here, $\{g,\kappa,\gamma\}=2\pi\times\{4.6,2.5,3.0\}$ MHz are the atom-cavity coupling strength, the cavity-field decay rate, and the atomic polarization decay rate, respectively. Laser-cooled atoms from a three-dimensional magneto-optical trap (MOT) are transported into the cavity mode with a far-detuned dipole trap before the tweezer traps are switched on to capture the atoms \cite{seubert2025}. A set of static tweezer beams is generated by diffracting a \SI{797}{\nano\meter} laser beam from a multi-tone radiofrequency wave in a two-dimensional (2D) acousto-optical deflector (AOD) and subsequently tightly focusing it into the cavity mode via an objective with a high NA=0.42, see Fig. \ref{fig:Fig1}(a). We generate arrays with $7\times5$ tweezer traps. A second 2D AOD generates a dynamic, tightly focused single-atom-addressing beam, allowing us to sequentially probe each static tweezer trap with an imaging beam (IB) resonant with the $D_2$ transition of \isotope[87]{Rb} \cite{steck2001}. Additionally, the dynamic addressing beam is later employed as a tweezer to rearrange and sort an initially stochastically filled static tweezer array. For this, we switch between two light colors for the dynamic beam: \SI{780}{\nano\meter} for probing the static tweezer traps and \SI{797}{\nano\meter} for atom rearrangements.  

After the tweezer traps are switched on, the static tweezer array is stochastically filled with either zero or one atom in each tweezer trap \cite{schlosser2001}. Two global cooling beams at a $45$ degree angle from opposite directions in a lin$\perp$lin configuration are used to realize polarization-gradient Sisyphus cooling of all atoms in the array \cite{dalibard_1989}. The scattered cooling light is collected by the objective and guided to the EMCCD camera for conventional imaging. An example of this EMCCD camera picture is shown in Fig. \ref{fig:Fig1}(b). We employ an exposure time of \SI{350}{\milli\second}, which is limited by the effective NA of 0.31, due to geometric constraints imposed by the cavity mirrors \cite{hartung2024, seubert2025}. In free space, imaging times of \SI{10}{\milli\second} for large arrays of alkaline atoms have been reported \cite{bluvstein_2025}. Recently, free-space sub-millisecond imaging was realized using two objectives, a photodetector array and real-time feedback to protect atoms from excessive heating \cite{zeng2026}.

In the following, we use the fast SPC instead of the slow EMCCD camera. To this end, the dynamic addressing beam is employed to generate a tightly focused laser beam resonant with the $D_2$ line of \isotope[87]{Rb}. Specifically, we drive the transition $\ket{\text{F}=2}{\rightarrow}\ket{\text{F'}=3}$. This beam is sequentially steered over the static tweezer array. By tuning the cavity to resonance with the same transition via Purcell enhancement, the light scattered by the targeted atoms is efficiently collected in the cavity. The photons leave the single-sided cavity via the outcoupling mirror and propagate to a superconducting nanowire detector. The overall photon detection efficiency is $49\%$. The global cooling and repumper beams are switched on while taking the SPC image shown in Fig. \ref{fig:Fig1}(c). For further information, see the Supplemental Material \cite{supplement}.

\begin{figure}[t]
    \centering
    \includegraphics[width=1.0\columnwidth]{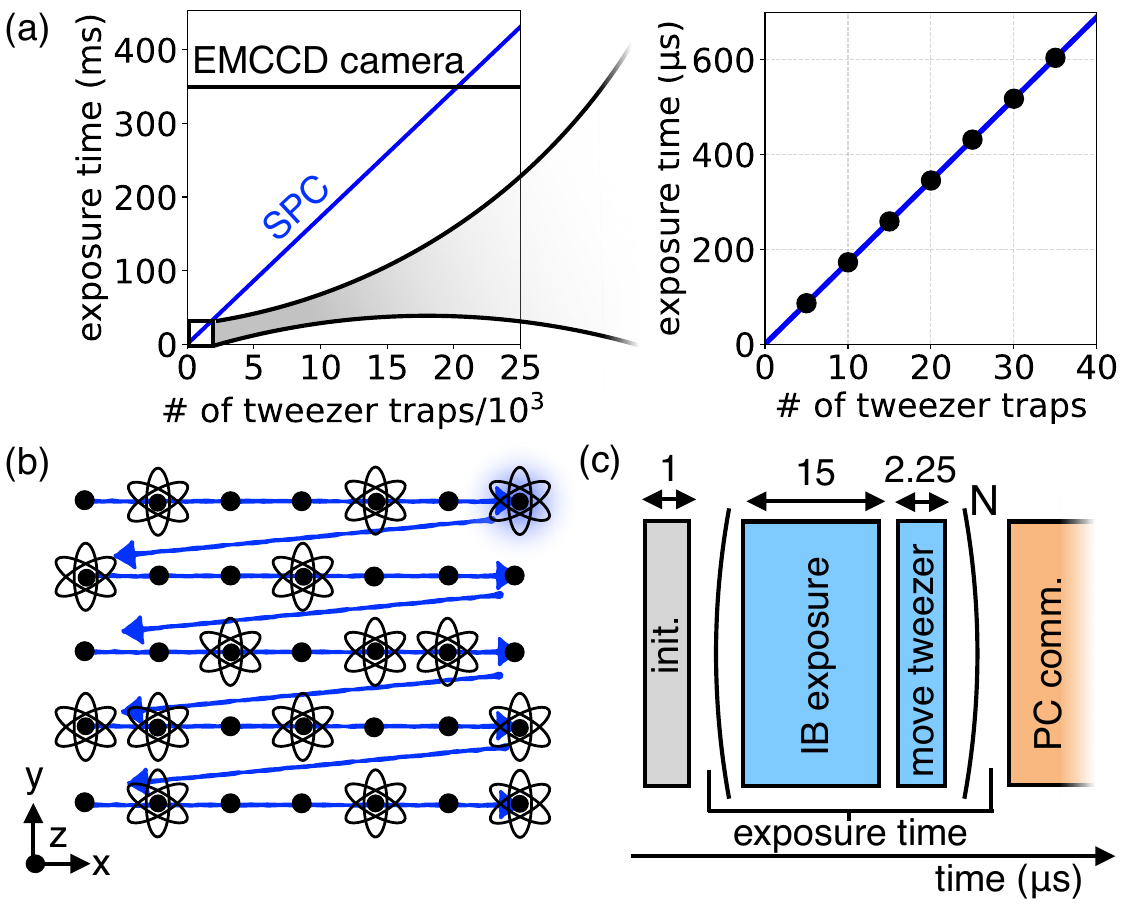}
    \caption{(a) Left plot: Comparison of exposure times of the SPC (blue) and the EMCCD (black). Right plot: Zoom in on a smaller number of tweezer traps. (b) Movement of the resonant dynamic tweezer trap over a partially filled atom array. The beam is moved row by row, from right to left and from top to bottom. Black dots indicate empty tweezer traps. (c) Timing sequence. After initialization of our control electronics (\SI{1}{\micro\second}) we perform occupancy detection (\SI{15}{\micro\second}) and movement to the next tweezer trap (\SI{2.25}{\micro\second}). The measurement result is then transferred to a PC in binary form, where it is processed and used to sort the array.}
    \label{fig:Fig2}
\end{figure}

In contrast to the previously employed EMCCD camera, which captures an image of the entire atom array, the SPC exposure time depends on the number of static tweezer traps since each trap must be probed with resonant light for a short time to check for the presence of an atom. Therefore, the exposure time of the SPC scales linearly with the number of tweezer traps. In practice, we use an exposure of \SI{15}{\micro\second} per tweezer trap and \SI{2.25}{\micro\second} to reinitialize our control electronics and move the beam to the next trap. Fig. \ref{fig:Fig2} (a) shows a comparison of the exposure times of our SPC and the EMCCD camera.

Extrapolation to larger arrays yields equal exposure times for both cameras at $\text{N}=20290$. Below this threshold, the SPC outperforms the previously employed EMCCD camera in exposure time. We note that this number of tweezers is not reachable with our cavity due to the restricted mode volume. Nevertheless, for small cavity-compatible tweezer arrays of tens to hundreds of atoms \cite{hartung2024, liu2022, ho2025}, the SPC provides a substantial speed advantage of almost three orders of magnitude. Fig. \ref{fig:Fig2}(b) shows the path of the resonant laser beam as it moves over the tweezer array row by row in a sequential manner. Fig. \ref{fig:Fig2}(c) shows the timing protocol of the SPC. \\

\begin{figure}[t]
    \centering
    \includegraphics[width=1.0\columnwidth]{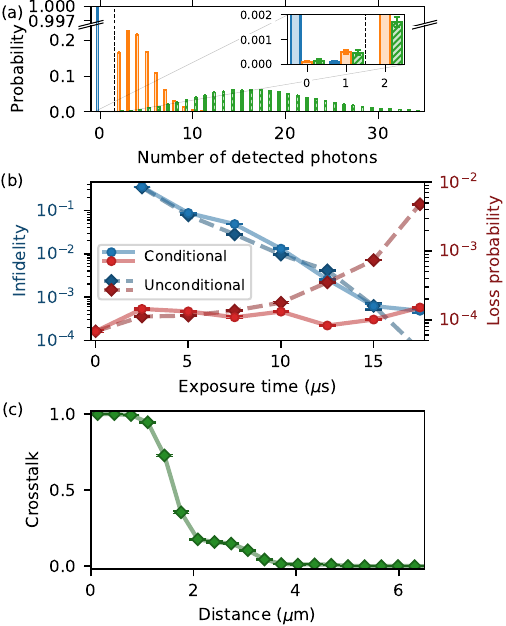}
    \caption{(a) Histograms showing the photon counting statistics for an empty/filled tweezer. For an exposure time of \SI{15}{\micro\second}, we obtain the blue/green histogram. The orange histogram shows the case where the IB is switched off after the SNSPD detected two photons. (b) Atom loss probability and occupancy infidelity as a function of exposure time. The solid/dashed curves correspond to the conditional/unconditional occupancy-detection protocol. (c) Cross-talk measurements. A resonant beam is placed at a distance next to an atom in a tweezer. The data show crosstalk as a function of distance.}
    \label{fig:Fig3}
\end{figure}
To characterize the single-atom discrimination fidelity, we prepare the cases of the presence or absence of a single atom at the center of the tweezer array and illuminate it with IB light. Fig. \ref{fig:Fig3}(a) shows the histogram of the detected photons for \SI{15}{\micro\second} IB exposure time for the presence (green) or absence (blue) of an atom. As shown in the inset, the two distributions are not fully separated. We define a threshold of $1.5$ detected photons, which either indicates the presence of an atom (detected photons > threshold) or its absence (detected photons < threshold). Using this threshold, we can correctly identify the presence (absence) of an atom with \SI{99.92+-0.02}{\percent} (\SI{100}{\percent}) probability. Since falsely detecting an atom in an empty tweezer is negligibly rare, given the low dark count rate of the SNSPD, we define the infidelity as the probability of failing to detect a present atom. In this example, it is \SI{0.08+-0.02}{\percent}. Increasing the length of the IB exposure time increases the mean number of detected photons. This leads to a larger separation between the no-atom and atom histogram distributions, resulting in a smaller infidelity. Therefore, decreasing the speed of the SPC increases the fidelity, and vice versa. However, long exposure times increase the probability of atom loss due to excessive heating caused by an increasing number of scattered photons (see Fig. \ref{fig:Fig3}(b)). To counteract this effect, we have implemented a conditional stop of the IB light as soon as two photons are detected. Compared to unconditional occupancy detection, the maximum exposure time remains unaffected. This leaves the histogram below two detected photons and therefore the infidelity unchanged. However, it drastically decreases the average number of scattered photons, thereby strongly reducing atom heating. The single-shot atom loss probability remains as low as \num{e-4} (see solid lines in Fig. \ref{fig:Fig3}(a, b)). We note that for an infinitely fast feedback loop, the histogram would turn into a delta function at two detected photons. Not only does the conditional stop of the IB protect the atom from excessive exposure to resonant light, but it also protects it from excessive IB power. This reduces the probability of atom loss. Therefore, it is possible to use much more IB power, increasing the fidelity without increasing the atom-loss probability. This makes the SPC performance robust to changes in the IB power, removing the requirement to actively stabilize the latter. Another figure of merit of the SPC performance is the crosstalk between different tweezer sites. We define the crosstalk as the probability of detecting the presence of an atom in a neighboring tweezer. To characterize the crosstalk, we trap one atom in the center of the tweezer array and change the pointing of the IB light while using the usual \SI{15}{\micro\second} exposure time. We observe that starting from a distance of \SI{5.2}{\micro\metre}, the crosstalk is below \num{e-3} (see Fig.\ref{fig:Fig3}(c)). In our experiments, the distance between two tweezer traps is \SI{6.5}{\micro\metre}. \\

\begin{figure}[t]
    \centering
    \includegraphics[width=1.0\columnwidth]{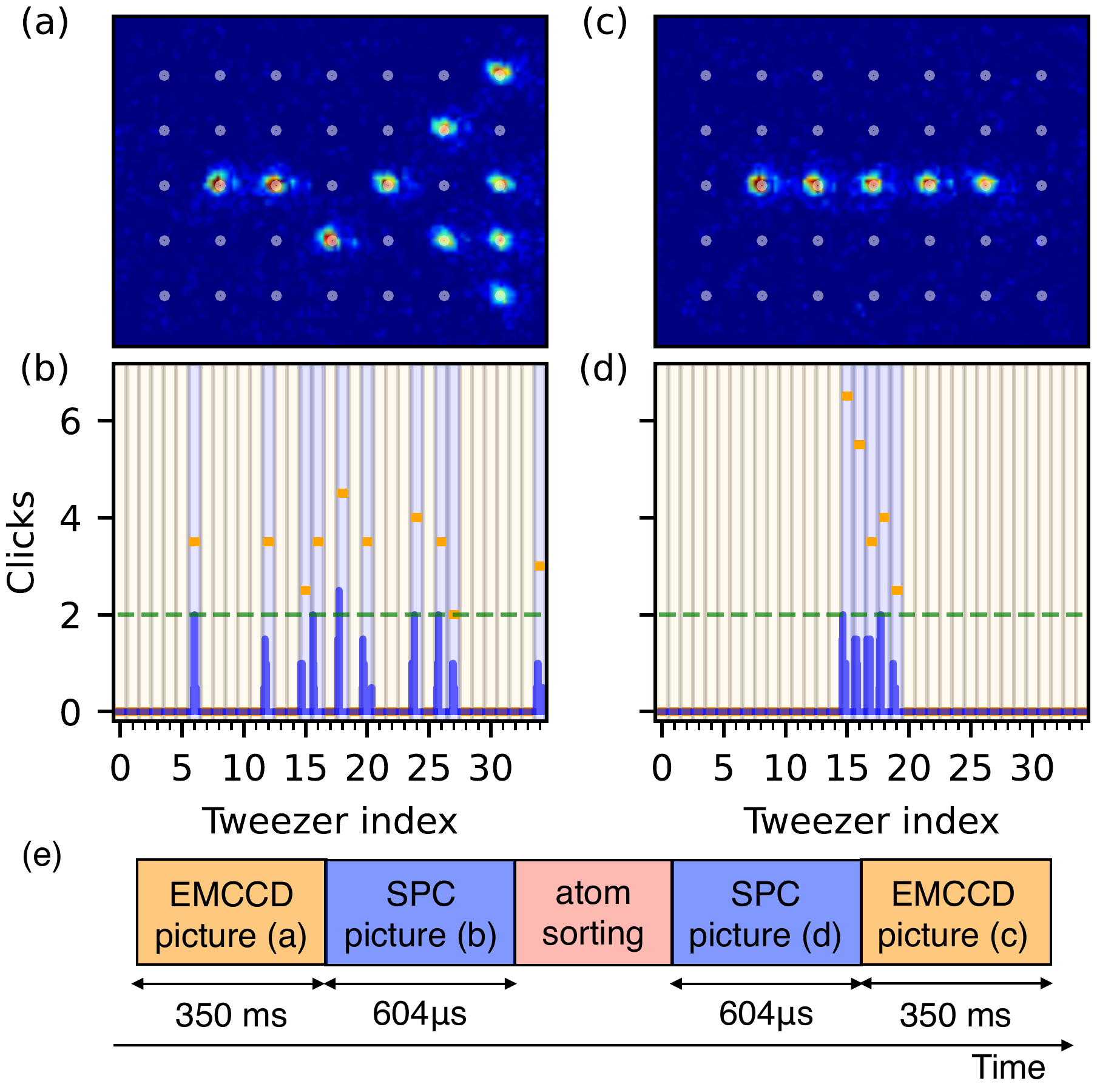}
    \caption{Rearrangement of atoms in a stochastically filled array of $7\times 5$ tweezers. (a)/(c) EMCCD camera picture before/after the rearrangement of the atoms. The white circles indicate the positions of the individual tweezers. The tweezer index starts at zero in the upper left corner and increases from left to right, row by row, see Fig.\ref{fig:Fig1}(b). (b)/(d) SPC picture before/after the rearrangement. In the rearrangement, five atoms were removed from the array on purpose to obtain an ordered string of the remaining atoms after the rearrangement. (e) Timing schematic. We take the EMCCD and SPC pictures in the order (a), (b), (d), (c). The EMCCD pictures only serve as cross-checks, while only the SPC information is used for atom rearrangements. For a detailed explanation of the SPC-based atom rearrangement, see the Supplemental Material \cite{supplement}.}
    \label{fig:Fig4}
\end{figure}

To highlight the strength of the SPC, we demonstrate the preparation of a defect-free array of atoms without using a conventional camera in Fig.~\ref{fig:Fig4}. To this end, the tweezer array is first stochastically loaded with atoms from the MOT, and then imaged using the EMCCD and SPC. Fig. \ref{fig:Fig4}(a)/(b) shows the images of this array with 10 atoms at random positions. The SPC picture is an unwrapped version of the path that the addressing beam follows, as shown in Fig.~\ref{fig:Fig2}(b). When scanning the IB along this path, we obtain a telegraph signal with each spike indicating the presence of a single atom in the $\text{n}^{\text{th}}$ tweezer trap. In our $7\times5$ tweezer array, we can determine the filling status of the atom array in \SI{604}{\micro\second}, almost three orders of magnitude faster than the EMCCD image. Once the state of the filling of the atom array is determined, we immediately begin \sout{with} the rearrangement process. Using the dynamic tweezer, the atoms are rearranged based on the binary data information of the SPC image. We move atoms in two dimensions in the rearrangement process. For this, we use a technique, which was previously employed with the EMCCD camera in \cite{seubert2025}, that has now been modified for use with the binary SPC information. To verify that a defect-free atomic array has been successfully prepared, we take another EMCCD/SPC image. Fig. \ref{fig:Fig4}(c)/(d) shows both pictures of the defect-free atom array after sorting and intentionally removing five atoms. For further information, see the Supplemental Material \cite{supplement}. \\

In conclusion, we have demonstrated how an optical cavity, combined with a tightly focused, dynamical laser beam, can be employed as a fast camera. With this SPC, we determine the state of a tweezer array that is partially filled with atoms. For our array size, the SPC is more than 500 times faster than the EMCCD-based imaging previously employed in our setup. We estimate that by optimizing the IB movement speed and working in the strongly saturated regime, the presented total SPC exposure time can be further reduced by a factor of $\approx 16$, see Supplemental Material \cite{supplement}. 

In tweezer-based neutral atom quantum computers \cite{bluvstein2024, chiu2025, manetsch2025}, the techniques developed in this work have the potential to enable fast, position-resolved state readout. To achieve this, the repumper laser is switched off, and a local state detection beam is pointed at the desired atomic qubit. 
To preserve the quantum states of the other atoms in the cavity, the qubits are encoded in states that do not couple to the state detection light. To read out a selected atom, one of its qubit states is transferred to the ground state of the state-detection transition, with which the cavity is actively brought into resonance. This technique could facilitate efficient and fast mid-circuit readout, see Supplemental Material \cite{supplement}. 

Beyond quantum computing, our method naturally applies to quantum network architectures \cite{main2025, castells2025, wang2025}, in which tweezer arrays in optical cavities are utilized for applications like quantum repeaters, quantum communication, distributed quantum sensing, and atomic clocks \cite{covey2023, Covey2025}. In all these settings, a moderate number of a few up to tens of atoms is enough to implement many desired network protocols, for example, entanglement swapping in a two-atom quantum repeater node. All these protocols profit from the fast detection provided by the SPC, as their duty cycles are substantially increased. This is relevant especially in the case of several connected network nodes, because the duty cycle of the combined system will scale exponentially with the number of nodes.\\

\section*{Acknowledgements}

\noindent We thank Lukas Hartung for experimental assistance in the early stages of this experiment, Mullai Sampangi Raman for contributions to FPGA programming, and Wolfram Welte for critical reading of the manuscript. This work was supported by the Bundesministerium f\"{u}r Forschung, Technologie und Raumfahrt through project QR.N (16KIS2189), by the Deutsche Forschungsgemeinschaft under Germany’s Excellence Strategy (MCQST, Project No. 390814868), and by the European Union’s Horizon Europe research and innovation program via the project QIA-Phase 1 (Grant Agreement No. 101102140). E.D. acknowledges financial support from the Max Planck-Harvard Research Center for Quantum Optics postdoctoral scholarship and from the Rita Levi Montalcini program Grant No. PGR21Q3ERW. S.W. acknowledges support from the Center for Integrated Quantum Science and Technology (IQST) and financial support from the German Research Foundation through Emmy Noether Grant No. WE 7554/1-1, and the Carl-Zeiss-Stiftung Center for Quantum Photonics (QPhoton). \\


%

\iftoggle{arXiv}{
	\clearpage 
	\title{Supplemental Material:\\
    A scanning Purcell camera monitoring neutral atoms in an optical-tweezer array
    }
    \maketitle
}{}
\label{supplement}

\section*{Atom coupling to the cavity mode}
\noindent In our setup, we use a \SI{771}{\nano\meter} locking beam to stabilize the length of our optical resonator, ensuring that the cavity is also in resonance with the atomic $D_2$ transition $\ket{\text{F}=2}\rightarrow\ket{\text{F'}=3}$. The level scheme of our atoms is shown in Fig.~\ref{fig:FigS1}. The IB, which is locally applied to individual tweezers, is resonant with the cavity and the $\ket{\text{F}=2}\rightarrow\ket{\text{F'}=3}$ transition. Although this transition is closed, an atom can potentially fall into the $\ket{\text{F}=1}$ states via off-resonant scattering. Therefore, we apply an additional repumper that efficiently pumps population back into the $\ket{\text{F}=2}$ states. This enables addressability by the imaging light of the IB. Both the repumper and the cooling beam are globally applied to all atoms in the tweezer array (orange laser beam in Fig. 1 (a) in the main text). The cooling beam is red-detuned by \SI{87}{\mega\hertz} with respect to the $\ket{\text{F}=2}\rightarrow\ket{\text{F'}=3}$ transition. Thus, all of the globally applied beams are detuned by more than 35 cavity linewidths, preventing scattering of this light into the cavity mode. 

\renewcommand{\thefigure}{S1}
\begin{figure}[htb]
    \centering
    \includegraphics[width=0.6\columnwidth]{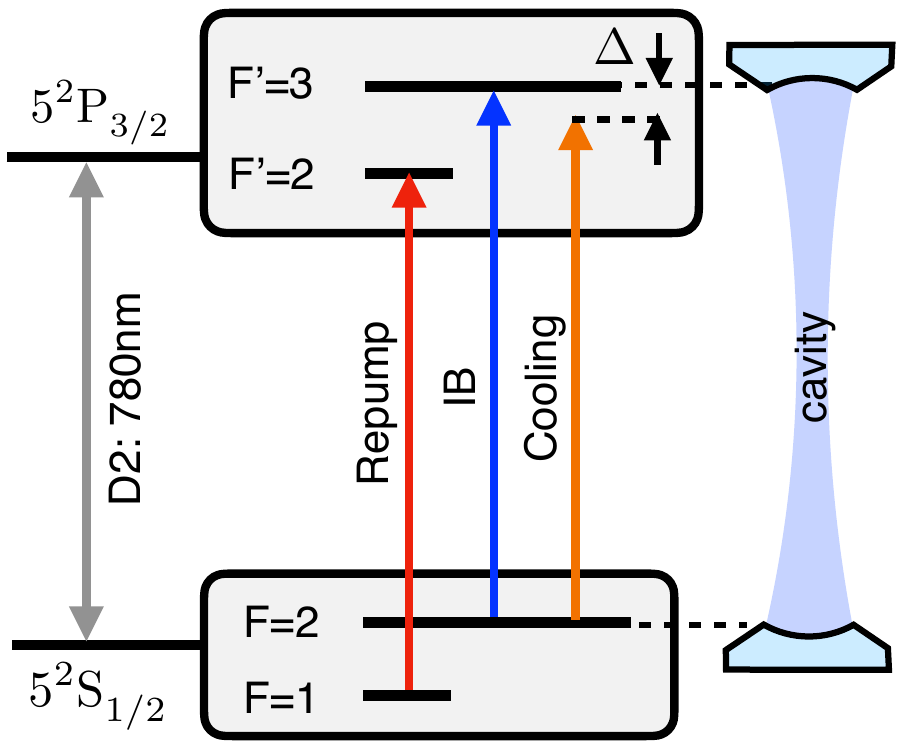}
    \caption{Level scheme of the \isotope[87]{Rb} atom. The state detection laser (blue) is addressing the $\ket{\text{F}=2}\rightarrow \ket{\text{F'}=3}$ transition while the repump beam (red) empties the $\ket{\text{F}=1}$ state. The cooling light itself is red-detuned from the IB transition by $\Delta=$ \SI{87}{\mega\hertz}. The cavity is locked to the $\ket{\text{F}=2}\rightarrow\ket{\text{F'}=3}$ transition. We use the convention that that $\ket{\text{F}}$ denotes the $5^2\text{S}_{1/2}$ ground state and $\ket{\text{F'}}$ denotes the $5^2\text{P}_{3/2}$ excited state.}
    \label{fig:FigS1}
\end{figure}

\section*{Timing of the rearrangement process}

\noindent Fig.~\ref{fig:FigS2} shows the timing of the rearrangement process. In part (a) of the figure, we show the protocol to rearrange a tweezer array based on an EMCCD camera image. This method was outlined in detail in \cite{seubert2025supp} and is not implemented in this work. We just show it for reference. Following an exposure time of \SI{350}{\milli\second}, we rearrange the array with the dynamic tweezer until we reach the ordered array. In this work, we do not perform the atom rearrangement based on the EMCCD camera pictures. In part (b), we show the timing protocol of the SPC. In general, for both types of camera, a picture of the array is taken before we start with the atom rearrangement. The rearrangement is based on the information of the respective image. The combined step of taking an image, followed by the rearrangement of the atoms, is repeated iteratively until an ordered atom array is prepared. In practice, we move at most five atoms per iteration, and the time for an atom movement depends on the length of the respective atom trajectory. We move the atoms with a speed of up to \SI{5}{\micro\metre\per\micro\second}.

\renewcommand{\thefigure}{S2}
\begin{figure}[htb]
    \centering
    \includegraphics[width=\columnwidth]{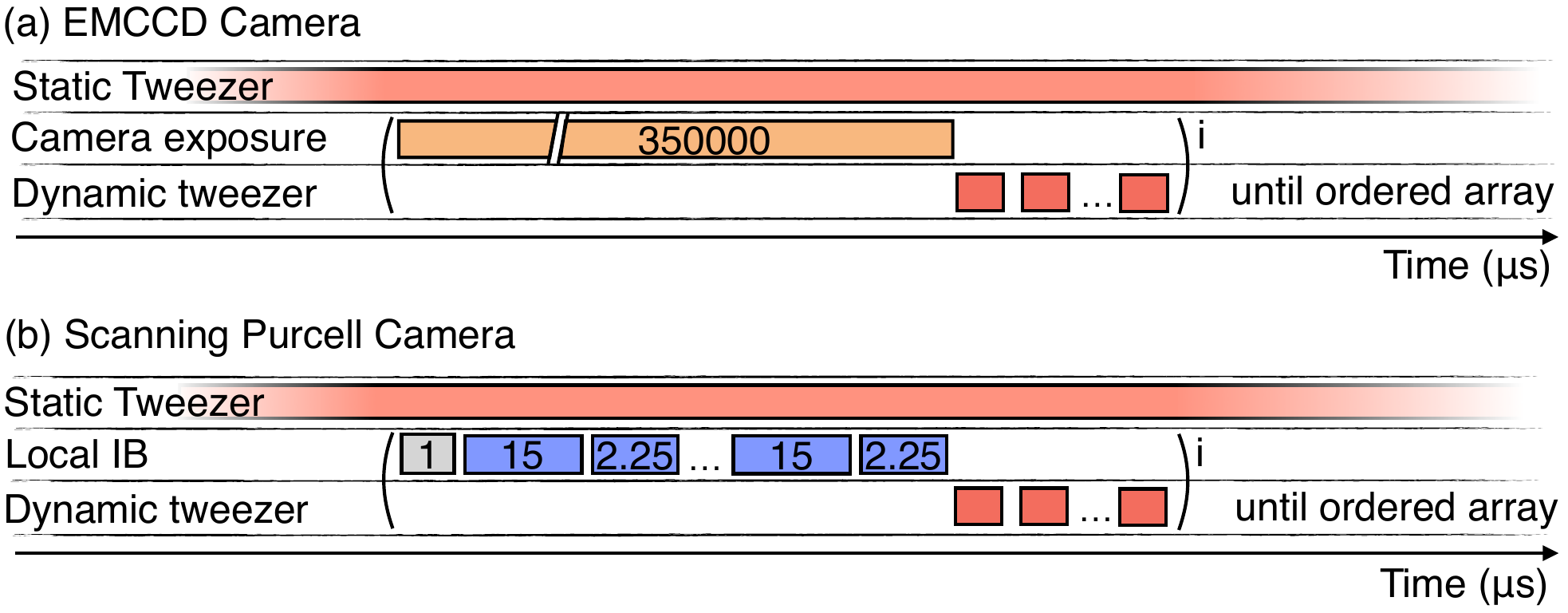}
    \caption{Timing of the EMCCD camera and the SPC. Numbers are given in units of \SI{}{\micro\second}. (a) EMCCD camera: After an exposure time of \SI{350}{\milli\second} (blue) to take the camera image, the dynamic tweezer is employed to rearrange the atom array in sequential steps (dark red). Each of the red boxes has a length that depends on the length of the atom trajectory. We move the atoms with a speed of up to \SI{470}{\micro\metre\per\milli\second}. This procedure is repeated $i$ times, until an ordered array of atoms is prepared. (b) SPC: After the control electronics are initialized for \SI{1}{\micro\second} (gray pulse), the local IB (blue) is moved from one tweezer size to the next. On each tweezer size, it remains on for \SI{15}{\micro\second} to determine the presence or absence of a single atom at the site, followed by \SI{2.25}{\micro\second} for setting our control electronics and the movement of the IB to the next tweezer trap. The information from the SPC is used to rearrange into an ordered array with the dynamic tweezer.}
    \label{fig:FigS2}
\end{figure}

\section*{Photon collection efficiency}

\noindent The total photon collection efficiency of the SPC is determined by the product of the photon collection efficiency in the cavity, the outcoupling probability, the transmission probability through the optics between the cavity and the detectors, and the efficiency of the detectors themselves. The following list contains the numerical values for these probabilities.
 
\begin{itemize}
\item Assuming ideal atom-cavity coupling, the photon collection efficiency in the cavity is given by $\frac{\kappa_{out}}{\kappa}\frac{2C}{2C+1}=0.74$ with $C=1.4$. The cavity outcoupling probability into the desired output mode is $\frac{\kappa_{out}}{\kappa}=0.92$.
\item Transmission of optical elements between the optical resonator and a fiber directing the light to the SNSPDs: $95(1)\%$.
\item Coupling efficiency into the optical fiber between the cavity and the SNSPD: $91(1)\%$
\item Transmission through the detection setup, fiber coupling, and transmission losses to the detectors: $90(1)\%$.
\item SNSPD efficiency at the wavelength $\lambda=$\SI{780}{\nano\meter}: $93.5(5)\%$.
\end{itemize}

Multiplying these numbers, the total detection efficiency is $\eta_{total}=49.3(10)\%$. 

\section*{Amount of scattered photons}

\noindent As shown in Fig. 3(b) in the main text, we can detect the occupancy of a tweezer trap after detecting only two photons with the SNSPDs using the conditional occupation detection protocol. For this, we scatter only about $4$ photons from the atom, and approximately half of them are detected by the SNSPDs (see previous section). In comparison, when using the conventional imaging technique with the EMCCD, we illuminate the atom for a fixed time of \SI{350}{\milli\second}. The scattering rate is 
\begin{equation}
R_{scatt}=\frac{\Gamma}{2}\frac{s}{1+s+(2\Delta/\Gamma)^2}
\end{equation}
where $s=I/I_{sat}$ is the saturation parameter and $\Gamma/2\pi=\SI{6}{\mega\hertz}$ is the linewidth of the transition. The saturation intensity is $I_{sat}=1.67 \text{mW/cm}^2$. We use a power of $67 \text{mW/cm}^2$ at a red-detuning of $\Delta=\,$\SI{87}{\mega\hertz}. Thus, with $s=40.1$, we get the scattering rate $R_{scatt}=\,$\SI{0.14}{\mega\hertz} and the number n of scattered photons in \SI{350}{\milli\second}:
\begin{equation}
n=R_{Scatt}\times\SI{350}{\milli\second}=48000.
\end{equation}
This is about four orders of magnitude more than with the conditional mode of the SPC. \\ \\
For the accumulated photon recoil, we make the following simple estimate. As our traps are about \SI{1}{\milli K} deep and the recoil by a single 780nm photon is 
\begin{equation}
E_R=\frac{p^2}{2m}=\frac{(\hbar k)^2}{2m},
\end{equation}
we get a heating per photon recoil of $E_R/k_B=\SI{0.18}{\micro K}$. This means that in case no cooling is applied, atom loss occurs after $\approx 5500$ photons were scattered. This number is much higher than the $4$ photons scattered in our conditional SPC protocol and much less than the $48000$ photons scattered in the \SI{350}{\milli\second} of the conventional imaging technique. We want to point out that in our conventional camera protocol, we typically do not lose the atoms as we are constantly cooling them using polarization gradient cooling (orange diagonal beam in Fig.1 (a) in the main text), which prevents the atoms from heating up and from escaping from the trap. This cooling beam is also applied during the SPC imaging.

\section*{State-selective readout for mid-circuit measurements}

\noindent The technique employed in the SPC can be slightly adjusted to enable mid-circuit readout in quantum computers based on neutral atoms in an optical tweezer array. It even allows reading out specific sub-arrays of a larger intra-cavity atom array. One way of realizing such a scheme relies on encoding the qubit in the $\ket{F=1, m_F=\pm1}$ states of the $F=1$ manifold. For state-selective readout, a controlled transfer of only the $\ket{F=1, m_F=+1}$ population to the $\ket{F=2}$ manifold is applied. In this scheme, in contrast to the SPC, the repumper light is switched off. 
Therefore, instead of the tweezer occupation, the IB now detects the $\ket{F=2}$ state. A bright atom indicates the $\ket{F=1, m_F=+1}$ state and a dark atom the $\ket{F=1, m_F=-1}$ state.
This is achieved in an atom-selective fashion. The technique thus allows for readout of a desired sub-ensemble of a larger intra-cavity atom array. Other qubits stored in atoms within the same cavity mode are not affected, because even if state-detection light circulates in the cavity before it is coupled out, it never interacts with the qubit states residing in the $\ket{F=1}$ manifold. Thus, only one atom is read out at a time, in a sequential fashion. Importantly, in this scheme, the state transfer for readout to the $\ket{F=2}$ manifold needs to be implemented with minimal crosstalk. The principle of selectively addressing atoms within a macroscopic cavity was demonstrated in \cite{langenfeld2025supp}. 

\section*{Crosstalk}

\noindent As shown in Fig. 3(c) in the main text, an occupancy readout using the imaging beam is accompanied by readout crosstalk introduced by cross-illumination. In our experiments, we chose a \SI{6.5}{\micro\meter} spacing to ensure minimal crosstalk. Our measurements show that at tweezer spacings of \SI{4.0}{\micro\meter}, \SI{5.0}{\micro\meter} and \SI{6.0}{\micro\meter}, the crosstalk assumes values of $1.1\times10^{-2}$, $1.3\times 10^{-3}$, and $1.2\times10^{-3}$, respectively. Below \SI{4.0}{\micro\meter}, the crosstalk significantly increases. When allowing a crosstalk level of \num{e-3}, a packing of \SI{5.0}{\micro\meter} is still tolerable, giving a factor of $(6.5/5.0)^2=1.69$ increase in the atom number on the same two-dimensional area in the cavity mode. As shown in  Figure 3 (c), we also observe a pedestal in the crosstalk curve in the range between \SI{2}{\micro\meter} and \SI{4}{\micro\meter}. This pedestal originates from a non-Gaussian shape of our addressing beam. We estimate that by careful beam shaping of a Gaussian beam, crosstalk levels below \num{e-3} are possible for tweezer spacings of \SI{4}{\micro\meter}. This would result in an improvement factor of $(6.5/4)^2=2.64$ in the atom number within the same area in the cavity. 
A further option to reduce the cross-talk lies in applying a light shift to all atoms except the intended one. While cross-illumination is still present, the light shift of the neighboring atoms ensures a decoupling of these atoms from the imaging light. This technique allows for an even denser packing of the atoms.

\section*{Routes to further SPC speedup}

\noindent In this section, we discuss several parameters to further lower the total SPC readout time. Specifically, we consider cavities with a higher cooperativity, a larger photon collection efficiency, a reduced IB switching time, and a larger IB power. The last control knob yields the largest improvement factor.

The probability of collecting a photon emitted from an atom and coupling it out of the cavity is $\eta=\frac{\kappa_{out}}{\kappa}\frac{2C}{2C+1}$. In our experiment, We have up to $C=1.4$ and $\frac{\kappa_{out}}{\kappa}=2.3/2.5=0.92$. Therefore, in the current implementation, $\eta=0.68$. A smaller mode volume leads to a larger value of $C$, and in fiber cavities or nanophotonic cavities, smaller mode volumes were realized. However, a smaller mode volume also leads to stronger spatial constraints for the intra-cavity atom array and to clipping of the strongly diverging tweezer beams on the nearby cavity structures. Recently, it was demonstrated that a fiber cavity containing a tweezer array can achieve a single-atom cooperativity of $C=173$ on the cycling transition of \isotope[87]{Rb} \cite{roschinski2026supp}. Averaged over all transitions on the D2 line, we expect an averaged cooperativity of $\approx 60$. Assuming the same outcoupling fraction $\frac{\kappa_{out}}{\kappa}=2.3/2.5=0.92$, one gets an efficiency of $\eta=91\%$, and thus a factor of 1.34 improvement in the speed. Thus, speed improvements by building smaller cavities are possible, but not by orders of magnitude.

Another parameter to optimize to increase the SPC readout speed is the total photon detection efficiency. In this detection efficiency, we need to take into account the losses between the cavity and the detector, and the SNSPD's detection efficiency. Both can potentially be improved. We have made strong efforts to bring it close to the $50\%$ mark. This number could be further improved by using specially coated low-loss optics and improved mode matching into the fiber, directing the light to the SNSPDs. Another option would be free-space coupling into the SNSPDs.
We estimate that a combination of improved cooperativity and free-space coupling into the SNSPDs can give a speed improvement of a factor of 1.5 compared to our implementation.

Besides higher photon generation and detection efficiencies, another option to increase the speed of the SPC is to enhance the movement speed of the IB from one tweezer to the next. The required time has two contributions: the time to change the AOD pointing and the time to reinitialize the control electronics. In our experiment, the AOD switching time is given by \SI{600}{\nano\second}. It has been reported in the literature \cite{Yu2026supp} that carefully optimized AOM-based addressing systems can move an addressing beam within \SI{240}{\nano\second} over typical inter-atomic distances of a few micrometers. The time to reinitialize the control electronics, which runs in parallel to the beam switching, is therefore currently the limiting factor. With an optimized implementation, we could reduce this time significantly such that the overall IB switching time is merely limited by the time it takes to change the pointing: \SI{240}{\nano\second}.

We can also increase the speedup by using more laser power in the IB. As shown in Fig. 3(a) of the main text, we detect on average $\approx 15$ photons in \SI{15}{\micro\second}. With our detection efficiency of $\approx 50\%$, this yields a scattering rate of $2$ photons per microsecond. Working in the strongly saturated regime leads to a saturated scattering rate of $1/2\times g^2/\kappa=2\pi\times\SI{4.23}{\mega\hertz}$, meaning that we scatter $\approx 26.6$ Photons/\SI{}{\micro\second} into the cavity. On the detectors, we then detect $17.8$ Photons/\SI{}{\micro\second}. Compared to our current implementation, in this situation, the conditional switch-off protocol of the IB is even more important to avoid excessive heating of the atoms.

We now calculate the improvement factor in the SPC exposure time when using the improved beam switching time in combination with the increased laser power in the IB. We compare this to our current implementation, in which we need an exposure time of \SI{15}{\micro\second}+\SI{2.25}{\micro\second}=\SI{17.25}{\micro\second} per tweezer trap. In the optimized implementation, the illumination time is reduced to $\SI{15}{\micro\second}/17.8+\SI{0.24}{\micro\second}=\SI{1.08}{\micro\second}$. This yields an improvement factor of $17.25/1.08\approx16$. This would allow us to read out $\approx 9000$ atoms within \SI{10}{\milli\second}. Arrays with thousands of atoms are currently the largest tweezer arrays generated in free space. In a cavity environment, however, such large arrays are hard to implement, and we typically restrict ourselves to moderate-size arrays of tens of atoms.\\ \\

\makeatletter
\renewcommand{\@biblabel}[1]{[S#1]}
\makeatother

\end{document}